\documentclass[twocolumn]{aastex701}
\usepackage{amsmath}
\usepackage{xcolor}

\newcommand{\Ek}[1]{E_{\mathrm{k,#1,iso}}}

\shorttitle{Reilluminating Shocked Electrons in EP250302a}
\shortauthors{Chen et al.}
\begin{document}

\title{Previously Shocked Electrons as an Energy Reservoir: The Optical Rebrightening of EP250302a in a Refreshed Shock}

\author[orcid=0000-0002-0926-5406]{Zhi-Lin Chen}
\affiliation{College of Physics and Electronic Information Engineering, Guangxi Minzu Normal University, \\Chongzuo 532200, Guangxi, People's Republic of China}
\affiliation{Guangxi Key Laboratory for Relativistic Astrophysics, School of Physical Science and Technology, Guangxi University, \\Nanning 530004, People's Republic of China}
\email{lindabin@gxu.edu.cn}

\author[orcid=0000-0003-1474-293X]{Da-Bin Lin}
\affiliation{Guangxi Key Laboratory for Relativistic Astrophysics, School of Physical Science and Technology, Guangxi University, \\Nanning 530004, People's Republic of China}
\email[show]{lindabin@gxu.edu.cn}

\begin{abstract}
Late-time rebrightenings are a striking feature of several fast X-ray transients discovered by the Einstein Probe (EP), yet their origin is debated.
A refreshed shock from a two-shell collision is a widely invoked explanation, but many such models require the later shell to carry substantially more kinetic energy than the prompt shell, implying an implausibly low radiative efficiency that conflicts with expectations of reduced baryon entrainment in late outflows. 
We develop a refreshed-shock framework that follows the transport of previously shock-accelerated electrons and the pre-existing magnetic field from the upstream into the downstream region. 
Because these electrons cool slowly, they retain much of the energy deposited by the earlier shock; at the refreshed shock, their synchrotron emission is enhanced by adiabatic compression and magnetic-field amplification, yielding optical rebrightenings like those observed in EP afterglows. 
Applied to EP250302a, the model reproduces its optical rebrightening, and our Markov Chain Monte Carlo analysis gives posterior median radiative efficiencies of $\sim6.2\%$ and $\sim5.3\%$ for the prompt emission and the late X-ray flare, respectively, together with a late-to-prompt isotropic-equivalent kinetic-energy ratio of $\sim0.34$. 
These comparable efficiencies remove any need for an extremely inefficient late flare. 
We therefore identify previously shocked electrons as an important energy reservoir in refreshed shocks, substantially easing the kinetic-energy budget demanded of the later shell.
\end{abstract}

\section{Introduction}\label{sec:intro}
Since its launch in January 2024, the Einstein Probe (EP) mission has detected more than 100 candidate extragalactic fast X-ray transients (FXTs) \citep{Yuan2015EinsteinProbe,Yuan2025EinsteinProbeScience,EP2509_07141}.
Some EP transients have also been detected by gamma-ray instruments such as Fermi/GBM, establishing a direct connection with long-duration gamma-ray bursts (GRBs) \citep{EP2407_10156,EP2404_16425}.
Other events lack detectable gamma-ray counterparts, possibly because of softer prompt spectra or gamma-ray fluxes below current detection thresholds \citep{EP261028734}.
In addition, some EP transients are associated with broad-lined Type Ic supernovae (SNe Ic-BL), as also observed for some long GRBs \citep{Sun2025EP240414a,EP2504_17034}.
Population studies of their redshift distributions and inferred formation histories further support a common origin in massive-star core collapse for many EP FXTs and long GRBs \citep{EP2509_07141,EP2510_10267}.
However, the unusually soft prompt spectra and distinct energetics of some EP FXTs suggest that massive-star collapse can produce a broader range of relativistic outflows than is apparent from gamma-ray-selected GRB samples \citep{EP2509_04551,EP260714317}.
For example, EP241113a has been interpreted as an energetic “dirty fireball” with substantial baryon loading and an unusually low initial Lorentz factor ($\Gamma \sim 20$), which makes it lie far from typical GRBs in the Amati plane \citep{Sun2025EP240414a,Dai2026EP241113a}.

An interesting feature of several reported EP transients is the presence of pronounced rebrightenings that peak between tens of minutes and several days after the trigger, following an initial afterglow decline and preceding the peak of any associated supernova emission.
For example, the optical rebrightenings in EP240414a and EP241021a peak at approximately 4 and 8 days after the trigger, respectively \citep{Sun2025EP240414a,Busmann2025EP241021a}, with an X-ray rebrightening also observed in EP241021a \citep{Gianfagna2025EP241021a}.
On a shorter timescale, EP250302a shows a narrow X-ray flare peaking at $\sim 1.5$~ks and a broader optical rebrightening peaking at $\sim 2.5$~ks \citep{Fu2026EP250302a}.
Such a phenomenon has attracted considerable attention from the community, and various models have been proposed to explain these events.
For EP240414a \citep{Sun2025EP240414a}, proposed explanations include an off-axis jet--cocoon system \citep{Zheng2025EP240414a} and a structured jet crossing a stellar-wind termination shock \citep{Ren2026WindBubble}.
For EP241021a \citep{Busmann2025EP241021a}, proposed models include a structured jet whose narrow core is viewed off-axis \citep{Gianfagna2025EP241021a} and magnetar-heated ejecta producing the optical bump, with X-rays escaping from a pulsar wind nebula \citep{Wu2025EP241021a}.
In addition, \citet{Li2026UnifiedFXT} proposed a unified magnetar-powered model for EP240414a and EP250108a, attributing the optical rebrightening of EP240414a to the leakage of nonthermal emission from a pulsar wind nebula through the surrounding cocoon as the cocoon becomes transparent.
For EP250302a, \citet{Fu2026EP250302a} interpreted the optical rebrightening in terms of a refreshed shock.

The refreshed-shock scenario is a promising candidate for explaining the rebrightenings of EP transients and gamma-ray bursts (GRBs) \citep{Srivastav2025EP240414a,Busmann2025EP241021a,Fu2026EP250302a}.
In this scenario, collisions between the decelerating blast wave driven by the prompt shell and a late shell can lead to the formation of a new shock.
However, some refreshed-shock studies invoke a substantially larger kinetic-energy reservoir in the late shell than in the prompt-phase shell, which could also imply a low radiative efficiency for an associated late-time X-ray flare.
For example, the post-injection blast-wave kinetic energies inferred for GRB~140304A, GRB~160821B, and GRB~210704A are approximately 8, 12.5, and 18 times their initial values, respectively \citep{Laskar2018GRB140304A,Lamb2019GRB160821B,Pieterse2026GRB210704A}.
For GRB~160821B, \citet{Lamb2019GRB160821B} further estimated a radiative efficiency of $\eta\sim10^{-3}$ for the extended X-ray emission.
Similarly, in the case of EP250302a, \citet{Fu2026EP250302a} adopted an isotropic-equivalent kinetic energy for the late shell that was approximately five times that of the prompt shell, implying a radiative efficiency of $5.7\times10^{-3}$ for the X-ray flare.
For GRB~250221A, \citet{AnguloValdez2026} reproduced the optical rebrightening with continuous energy injection amounting to approximately 4.5 times the isotropic-equivalent kinetic energy of the initial shell.

These high kinetic-energy budgets for the late shells raise a natural question: does a bright optical rebrightening necessarily require a late, kinetically dominant shell with a correspondingly low radiative efficiency?
Collapsar simulations suggest that later outflows with reduced mixing can experience less baryon entrainment and reach higher speeds \citep{Gottlieb2021Structure,Gottlieb2025}.
If the late X-ray flare originates from photospheric emission, reduced baryon loading in the late shell can lead to a higher radiative efficiency \citep{Gottlieb2019Photosphere}.
An extremely inefficient late shell could therefore be in tension with this expectation.

In this paper, we study refreshed shocks by considering the transport of previously shock-accelerated electrons into the downstream region.
We present the details of the model in Section~\ref{sec:model}, its application to EP250302a in Section~\ref{sec:application}, and our discussion and conclusions in Section~\ref{sec:discussion}.

\section{A Refreshed Shock with an Electron Energy Reservoir}\label{sec:model}
\subsection{Dynamics}

Refreshed-shock scenarios encompass both continuous velocity stratification and discrete shell collisions \citep{ReesMeszaros1998,SariMeszaros2000,ZhangMeszaros2002,Ayache2020,Anderson2025GRB231117A,AnguloValdez2026}.
Here, we focus on the latter case, in which a relativistic shell launched by the central engine and accompanied by an observed X-ray flare catches up with an earlier, decelerating blast wave driven by the prompt shell.
Our previous work considered a similar scenario involving an early precursor shell and a later main-burst shell \citep{Chen2026Precursor,2013MNRAS.433.2107N,2018pgrb.book.....Z}.
Building on this work, we develop a refreshed-shock framework and distinguish the different regions according to their positions relative to the shock fronts and the contact discontinuity.
The notation for the regions follows that of our previous work.

The prompt shell first interacts with the circumburst medium (CBM), with the initial forward and reverse shocks producing the shocked CBM (Region~$\hat{2}$) and the shocked material of the prompt shell (Region~$\hat{3}$), respectively.
In the collision phase, the interaction drives a refreshed forward shock (FS) into the blast wave produced by the prompt shell, while a reverse shock (RS) propagates into the later unshocked shell.
We divide the refreshed-shock system into four regions: the material ahead of the refreshed FS (Region~1), the material processed by the refreshed FS (Region~2), the reverse-shocked material of the later shell (Region~3), and the unshocked later shell (Region~4).
Regions~2 and~3 are separated by a contact discontinuity.
As it propagates outward through Region~1, the refreshed FS successively encounters the shocked material of the prompt shell (Region~$\hat{3}$), the previously shocked CBM (Region~$\hat{2}$), and finally the unshocked CBM.

The initial Lorentz factor of the unshocked late shell (Region~$4$) is $\Gamma_0$.
For the refreshed-shock system, we assume that Regions~2 and~3 have the same pressure and bulk Lorentz factor $\Gamma=\Gamma_2=\Gamma_3$.
The comoving internal energies of Regions~2 and~3 are denoted by $U_2$ and $U_3$, respectively.
The rest masses swept up by the refreshed forward shock and the reverse shock are denoted by $m$ and $M_{0,3}$, respectively.
To account for the internal energy of the shocked regions in the progenitor frame, we use the effective Lorentz factor $\Gamma_{\mathrm{eff}}=(\hat{\gamma}\Gamma^2-\hat{\gamma}+1)/\Gamma$, where the adiabatic index $\hat{\gamma}$ is evaluated using the polynomial fit from \cite{Peer2012}.

The bulk Lorentz factor of the refreshed shock then evolves according to
\begin{equation}
\begin{aligned}
 &\left[(M_{0,3}+m)c^2+(U_2+U_3)
  \frac{\partial\Gamma_{\mathrm{eff}}}{\partial\Gamma}\right]
  \frac{d\Gamma}{dt}\\
 &\quad=-\big[\Gamma-\Gamma_1
       +\Gamma_{\mathrm{eff}}(\gamma_{21}-1)\big]c^2\frac{dm}{dt}\\
 &\qquad\phantom{=}
       -\big[\Gamma-\Gamma_0
       +\Gamma_{\mathrm{eff}}(\gamma_{34}-1)\big]c^2
       \frac{dM_{0,3}}{dt}\\
 &\qquad\phantom{=}
       -\Gamma_{\mathrm{eff}}
       \left(\frac{dU_{\mathrm{ad},2}}{dt}
             +\frac{dU_{\mathrm{ad},3}}{dt}\right).
\end{aligned}
\label{eq:refreshed-bulk}
\end{equation}
Here, $\Gamma_1$ and $\beta_1$ are the bulk Lorentz factor and dimensionless velocity of the material just ahead of the refreshed forward shock, whether in Region~$\hat{3}$, Region~$\hat{2}$, or the unshocked CBM (where $\Gamma_1=1$ and $\beta_1=0$).
The relative Lorentz factors are $\gamma_{21}=\Gamma\Gamma_1(1-\beta\beta_1)$ and $\gamma_{34}=\Gamma\Gamma_0(1-\beta\beta_0)$, where $\beta=(1-\Gamma^{-2})^{1/2}$ and $\beta_0=(1-\Gamma_0^{-2})^{1/2}$.
The derivative of $\Gamma_{\mathrm{eff}}$ with respect to $\Gamma$ is evaluated at fixed $\hat{\gamma}$, giving $\partial\Gamma_{\mathrm{eff}}/\partial\Gamma = \hat{\gamma} + (\hat{\gamma}-1)/\Gamma^2$.

While the refreshed forward shock crosses Region~$\hat{i}$ ($i=3$ or $2$), it transfers the swept-up rest mass $dm$ and the internal energy already carried by that material, $(U_{\mathrm{int},\hat{i}}/m_{\hat{i}})\,dm$, into Region~2.
Here, $U_{\mathrm{int},\hat{i}}$ and $m_{\hat{i}}$ are the comoving internal energy and rest mass of Region~$\hat{i}$, respectively.
The internal energies then evolve as
\begin{equation}
\begin{aligned}
 \frac{dU_2}{dt}
   &=(1-\varepsilon_2)(\gamma_{21}-1)c^2\frac{dm}{dt}
     +\frac{dU_{\mathrm{ad},2}}{dt}
     +\frac{U_{\mathrm{int},\hat{i}}}{m_{\hat{i}}}\frac{dm}{dt},\\
 \frac{dU_3}{dt}
   &=(1-\varepsilon_3)(\gamma_{34}-1)c^2\frac{dM_{0,3}}{dt}
     +\frac{dU_{\mathrm{ad},3}}{dt},
\end{aligned}
\label{eq:refreshed-thermal}
\end{equation}
where $\varepsilon_2$ and $\varepsilon_3$ are the radiative loss factors in
Regions~2 and~3, respectively, calculated following \citet{2008MNRAS.384.1483F}.
Once the refreshed forward shock enters the cold CBM, $\gamma_{21}=\Gamma$ and the upstream internal energy transfer term vanishes.

The rates at which the forward and reverse shocks sweep up mass are
\begin{equation}
\begin{aligned}
 \frac{dm}{dt}
 &=4\pi r_{\rm fs}^2\rho'_1\Gamma_1(\beta_{\rm fs}-\beta_1)c,\\
 \frac{dM_{0,3}}{dt}
 &=4\pi r_{\rm rs}^2\rho'_4\Gamma_0(\beta_0-\beta_{\rm rs})c.
\end{aligned}
\label{eq:refreshed-mass}
\end{equation}
Here $\rho'_1$ and $\rho'_4$ are comoving mass densities, and $r_{\rm fs}$, $r$, and $r_{\rm rs}$ denote the radii of the refreshed forward shock, the contact discontinuity, and the reverse shock, respectively.
In the progenitor frame, $dr/dt=\beta c$, $dr_{\rm fs}/dt=\beta_{\rm fs}c$, and $dr_{\rm rs}/dt=\beta_{\rm rs}c$.
We obtain $\beta_{\rm fs}$ from the hot-upstream jump conditions while the refreshed forward shock crosses the shocked Regions~$\hat{3}$ and $\hat{2}$, and use $\beta_{\rm fs}=4\beta/(3+\beta^2)$ (which is valid under strong shock conditions) in the CBM.
For the reverse shock, we retain the prescription of \cite{2013MNRAS.433.2107N}, $\beta_{\rm rs}=(\beta-\beta_3)/(1-\beta\beta_3)$ with $\beta_3=(1-\gamma_{34}^{-2})^{1/2}/3$, restricted to $0\leq\beta_{\rm rs}\leq\beta$.
After the reverse shock has crossed Region~4, $dM_{0,3}/dt=0$.

\subsection{Relativistic Rankine--Hugoniot jump conditions}

While the refreshed forward shock crosses Regions~$\hat{3}$ and~$\hat{2}$, it propagates into a hot, moving medium.
In this paper, we utilize the relativistic Rankine--Hugoniot jump conditions to calculate the refreshed forward shock velocity and the downstream thermodynamic state, retaining the internal energy and pressure of the swept-up material.
We neglect magnetic stresses in the jump conditions.

In the rest frame of the refreshed forward shock, the upstream medium in Region~$\hat{i}$ ($i=3$ or $2$) is swept into the downstream region (Region~2).
Based on the conservation of rest mass, energy, and momentum, we have
\begin{equation}
\begin{aligned}
 \rho'_{\hat{i}} u_{\hat{i}s}
   &= \rho'_2 u_{2s},\\
 w'_{\hat{i}} \gamma_{\hat{i}s}u_{\hat{i}s}
   &= w'_2 \gamma_{2s}u_{2s},\\
 w'_{\hat{i}} u_{\hat{i}s}^{2}+p'_{\hat{i}}
   &= w'_2 u_{2s}^{2}+p'_2,
\end{aligned}
\label{eq:refreshed-RH}
\end{equation}
where $\rho'$, $e'$, and $p'$ denote the comoving rest-mass density, internal energy density excluding rest-mass energy, and pressure, respectively, and $w'=\rho'c^2+e'+p'$ is the comoving enthalpy density.
The subscripts $\hat{i}$ and $2$ refer to the upstream and downstream regions of the refreshed forward shock, respectively.
The subscript $s$ indicates that the corresponding physical quantities are measured in the rest frame of the refreshed forward shock.
The quantities $u_{\hat{i}s}=\gamma_{\hat{i}s}\beta_{\hat{i}s}$ and $u_{2s}=\gamma_{2s}\beta_{2s}$ describe the fluid motion in the shock rest frame, where $\gamma_{\hat{i}s}=(1-\beta_{\hat{i}s}^{2})^{-1/2}$ and $\gamma_{2s}=(1-\beta_{2s}^{2})^{-1/2}$, with $\beta_{\hat{i}s}$ and $\beta_{2s}$ denoting the corresponding velocity magnitudes in units of $c$.
For an outward-propagating forward shock, $\beta_{\hat{i}s}=(\beta_{\rm fs}-\beta_{\hat{i}})/(1-\beta_{\rm fs}\beta_{\hat{i}})$ and $\beta_{2s}=(\beta_{\rm fs}-\beta_2)/(1-\beta_{\rm fs}\beta_2)$, where $\beta_{\rm fs}$, $\beta_{\hat{i}}$, and $\beta_2$ are measured in the progenitor frame.

We close the jump conditions with $p'_{\hat{i}}=(\hat{\gamma}_{\hat{i}}-1)e'_{\hat{i}}$ and $p'_2=(\hat{\gamma}_2-1)e'_2$, evaluating the adiabatic index in each region from the temperature-dependent polynomial fit adopted by \citet{Peer2012}.
For this calculation, the dimensionless temperatures $\Theta_{\hat{i}}=p'_{\hat{i}}/(\rho'_{\hat{i}}c^2)$ and $\Theta_2=p'_2/(\rho'_2c^2)$ are determined self-consistently with the local internal energy and rest-mass densities.
While the refreshed forward shock crosses Region~$\hat{i}$, the upstream quantities $\rho'_{\hat{i}}$, $e'_{\hat{i}}$, and $\Gamma_{\hat{i}}$ are obtained from the dynamical evolution of that region.
Given this upstream state and the downstream bulk Lorentz factor $\Gamma_2=\Gamma$ from the dynamical evolution, we solve Equation~\ref{eq:refreshed-RH} numerically for $\beta_{\rm fs}$, $\rho'_2$, $p'_2$, and $e'_2$.
We select the compressive shock solution with $\rho'_2>\rho'_{\hat{i}}$, $p'_2>p'_{\hat{i}}$, and a shock speed exceeding the upstream sound speed in the upstream rest frame.
The resulting compression ratio, $C_{\rm RH}=\rho'_2/\rho'_{\hat{i}}=u_{\hat{i}s}/u_{2s}$, is then used to calculate the compression of the swept-up electron population and magnetic field.

\subsection{Electron evolution and transfer}
\textit{Electron evolution.}
We evolve the electron number distribution,
$\mathcal{N}(\gamma_{\rm e},t')=dN_{\rm e}/d\gamma_{\rm e}$,
in the local comoving frame by solving the continuity equation
\citep{2008MNRAS.384.1483F,Chen2026Precursor},
\begin{equation}
 \frac{\partial\mathcal{N}}{\partial t'}
 +\frac{\partial}{\partial\gamma_{\rm e}}
  \left(\dot{\gamma}_{\rm e}\mathcal{N}\right)
 =Q_{\rm in}-Q_{\rm out},
\label{eq:continuity}
\end{equation}
where the source term $Q_{\rm in}$ and the sink term $Q_{\rm out}$ describe electron injection into the region and electron transfer out of the region, respectively.

A power law is often assumed for the injection spectrum; for example, the forward-shock electron injection spectrum is $Q_{\rm fs}(\gamma_{\rm e}/\gamma_{\rm m,fs})^{-p_{\rm fs}}$.
The normalization $Q_{\rm fs}$ is determined by solving the particle-number and energy conservation equations \citep{Chen2026Precursor},
\begin{equation}
\begin{aligned}
 &\int_{\gamma_{\rm m,fs}}^{\gamma_{\rm max,fs}}
 Q_{\rm fs}
 \left(\frac{\gamma_{\rm e}}{\gamma_{\rm m,fs}}\right)^{-p_{\rm fs}}
 d\gamma_{\rm e}
 =4\xi_{\rm e,fs}\Gamma_{\rm }n_{\rm CBM},\\
 &\int_{\gamma_{\rm m,fs}}^{\gamma_{\rm max,fs}}
 \gamma_{\rm e}m_{\rm e}c^2 Q_{\rm fs}
 \left(\frac{\gamma_{\rm e}}{\gamma_{\rm m,fs}}\right)^{-p_{\rm fs}}
 d\gamma_{\rm e}\\
 &\qquad
 =4\varepsilon_{\rm e,fs}\Gamma_{\rm }
 (\Gamma_{\rm }-1)n_{\rm CBM}m_{\rm p}c^2.
\end{aligned}
\label{eq:electron-injection}
\end{equation}
Here, $p_{\rm fs}$ is the injection spectral index, and
$\gamma_{\rm m,fs}$ and $\gamma_{\rm max,fs}$ are the minimum and
maximum electron Lorentz factors in the comoving frame, respectively.
The minimum Lorentz factor is determined from
Equation~\ref{eq:electron-injection}; for $p_{\rm fs}>2$ and
$\gamma_{\rm max,fs}\gg\gamma_{\rm m,fs}\gg1$, it can be approximated as
$\gamma_{\rm m,fs}\simeq
[(p_{\rm fs}-2)/(p_{\rm fs}-1)]
(\varepsilon_{\rm e,fs}/\xi_{\rm e,fs})
(m_{\rm p}/m_{\rm e})(\Gamma_{\rm }-1)$.
The maximum Lorentz factor is given by
$\gamma_{\rm max,fs}
=[9m_{\rm e}^{2}c^{4}/(8B'_{\rm fs}q_{\rm e}^{3})]^{1/2}$,
where $B'_{\rm fs}$ is the magnetic-field strength in the forward-shocked region and $q_{\rm e}$ is the elementary charge.
The parameter $\xi_{\rm e,fs}$ is the fraction of swept-up electrons accelerated into the nonthermal distribution, while $\varepsilon_{\rm e,fs}$ is the fraction of the shock-dissipated energy assigned to these electrons.
The quantity $n_{\rm CBM}$ denotes the number density of the unshocked CBM.
The constants $m_{\rm e}$, $m_{\rm p}$, and $c$ are the electron mass, proton mass, and speed of light, respectively.
For the reverse-shock electrons, we determine the injection parameters following the same procedure as in Equation~\ref{eq:electron-injection}.

The electron energy-loss rate includes synchrotron, inverse-Compton,
and adiabatic cooling,
$\dot{\gamma}_{\rm e}=\dot{\gamma}_{\rm syn}
+\dot{\gamma}_{\rm IC}+\dot{\gamma}_{\rm ad}$,
with
$\dot{\gamma}_{\rm syn}
=-\sigma_{\rm T}B'^2(\gamma_{\rm e}^2-1)/(6\pi m_{\rm e}c)$.
Inverse-Compton cooling includes the Klein--Nishina effect
\citep{1970RvMP...42..237B}.
Synchrotron self-absorption is also included in our model; for each region, the attenuation factor is $(1-e^{-\tau_{\nu'}})/\tau_{\nu'}$, where $\tau_{\nu'}$ is the synchrotron self-absorption optical depth \citep{1958AuJPh..11..564T,1969ARA&A...7..375G}.

\textit{Electron transfer.}
The electrons downstream of the refreshed forward shock are those transferred from Regions~$\hat{3}$ and~$\hat{2}$.
Taking Region~$\hat{2}$ as an example, we label each sampled electron population by a mass coordinate sampled in logarithmic space, with earlier-injected populations assigned larger mass coordinates, and independently evolve its spectrum from its injection-time until the population is transferred to Region~2.
The refreshed forward shock encounters earlier-injected populations first and progresses from larger to smaller mass coordinates, such that a smaller cumulative mass swept up from Region~$\hat{2}$ corresponds to a larger mass coordinate.
Then, we can use the mass coordinate to retrieve the corresponding electron spectrum evolved to the current shock-crossing time.
The number of transferred electrons is determined by the swept-up mass fraction, with the same number removed from the upstream population and added to Region~2.
This treatment allows the refreshed forward shock to retain high-energy electrons that were recently accelerated by the preceding shock.
For Region~$\hat{3}$, we reverse the mass-coordinate ordering relative to Region~$\hat{2}$, because the most recently accelerated electrons encounter the refreshed forward shock first, whereas the earliest-injected electrons are transferred last.

\textit{Adiabatic energization.}
For an isotropic electron population in Region~$\hat{i}$ ($i=3$ or $2$), the refreshed forward shock energizes the transferred electron population through adiabatic momentum compression. 
The related momentum compression factor is $C_{\rm RH}^{1/3}$, giving
\begin{equation}
 \gamma_{{\rm e},2}
 =\left[1+C_{\rm RH}^{2/3}
 \left(\gamma_{{\rm e},\hat{i}}^2-1\right)\right]^{1/2},
\label{eq:mapping}
\end{equation}
where $\gamma_{{\rm e},\hat{i}}$ is the electron Lorentz factor in Region~$\hat{i}$.
The spectrum is remapped while conserving the transferred particle number, with the corresponding Jacobian given by $\left|d\gamma_{{\rm e},\hat{i}}/d\gamma_{{\rm e},2}\right|=\gamma_{{\rm e},2}/\left(C_{\rm RH}^{2/3}\gamma_{{\rm e},\hat{i}}\right)$.
Thus, the transferred electrons retain their previous cooling history, and no additional power-law distribution is assigned to this population.
Following our previous study, we assume that non-thermal electron acceleration at the refreshed forward shock is inefficient in the hot, magnetized upstream material \citep{Chen2026Precursor}.
This assumption is motivated by the suppression of non-thermal acceleration found in sufficiently magnetized perpendicular shocks (e.g., \citealp{2018MNRAS.477.5238P}).

\textit{Magnetic field compression.}
We also account for compression of the magnetic field in Region~$\hat{i}$ ($i=3$ or $2$).
For an upstream medium with an initially isotropic random magnetic field, the refreshed forward shock compresses the medium along the shock normal (assuming one-dimensional, flux-frozen compression), such that the magnetic field component parallel to the shock normal remains unchanged, whereas the two perpendicular components are amplified by $C_{\rm RH}$.
The resulting downstream field strength is
\begin{equation}
 B'_2=B'_{\hat{i}}
 \left(\frac{1+2C_{\rm RH}^{2}}{3}\right)^{1/2},
\label{eq:field}
\end{equation}
where $B'_{\hat{i}}$ is estimated from the corresponding leading-shock
state.
We do not add a newly generated magnetic-field component, consistent with our treatment of the transferred electrons.

\section{Application to EP250302a}\label{sec:application}
\subsection{Observations and modeling}

EP250302a is a fast X-ray transient detected by Einstein Probe at $z=1.131$ \citep{Dai2025EP250302a,Izzo2025EP250302a}, with a prompt X-ray duration of approximately $42$ s \citep{Fu2026EP250302a}.
The $1$-keV X-ray light curve exhibits an early bump, rising approximately as $t^{1.0}$, peaking a few hundred seconds after the trigger, and subsequently decaying as $t^{-1.0}$ until approximately $1.1$ ks.
Meanwhile, the early optical data obtained a few hundred seconds after the trigger also show an apparent declining trend.
Such multiband behavior is consistent with the predictions of the forward-shock model.
Subsequently, a narrow X-ray flare appears near $1.1$ ks and peaks near $1.5$ ks.
A broader optical rebrightening starts near $1.3$ ks and peaks near $2.5$ ks.
The narrow X-ray flare has no achromatic optical flare, indicating that it could originate directly from central-engine activity, such as fallback accretion \citep{Fu2026EP250302a}.
Besides, late-time observations reveal an optical excess at approximately $20$--$30$ days, consistent with supernova emission and supporting a massive-star origin \citep{OConnor2026EP250302a}.
\citet{Fu2026EP250302a} explained the optical rebrightening through a collision between the late shell associated with the above X-ray flare and the decelerating external blast wave driven by the prompt shell.
In their model, they fixed the isotropic-equivalent kinetic energies of the prompt and late shells at $2\times10^{52}$ and $10^{53}$ erg, respectively, with the late shell carrying five times the kinetic energy of the prompt shell.
Combined with the observed radiated energy of the X-ray flare, this energy budget implies a low X-ray radiative efficiency of $\eta_{\rm X}\simeq5.7\times10^{-3}$ for the late shell.

In this paper, we interpret the optical rebrightening using the refreshed-shock framework developed above, in which a later relativistic shell associated with the narrow X-ray flare catches up with the decelerating blast wave driven by the prompt shell.
Our model explicitly retains the energy stored in previously accelerated electrons and follows their transfer into the downstream region of the refreshed shock, accounting for compression of both the electrons and the pre-existing magnetic field.
The resulting enhancement of synchrotron emission allows this pre-existing electron energy reservoir to contribute to the optical rebrightening, potentially reducing the kinetic-energy requirement for the late shell and alleviating the low radiative efficiency inferred for the X-ray flare.
We attribute the narrow X-ray flare to internal emission from the late shell and treat it separately from the external-shock emission.
Accordingly, we exclude the X-ray data within approximately $1145$--$1728$ s from the afterglow fit below, while using the flare's radiated energy to evaluate the radiative efficiency of the late shell.

We adopt a Gaussian likelihood in logarithmic flux space. The log-likelihood is given by
\begin{equation}
\ln\mathcal{L}
=-\frac{1}{2}\sum_{\ell}\left[
\frac{(y_{\ell}-m_{\ell})^2}{s_{\ell}^2}
+\ln(2\pi s_{\ell}^2)\right],
\label{eq:objective}
\end{equation}
where $\ell$ indexes the included measurements, $y_{\ell}=\log_{10}F_{\ell}$ and $m_{\ell}=\log_{10}F_{{\rm model},\ell}$ are the observed and model logarithmic fluxes, respectively, and $s_{\ell}=|\sigma_{F,\ell}/F_{\ell}|/\ln10$ is the uncertainty obtained through first-order error propagation.
We sample the posterior distribution by combining this likelihood with the adopted parameter priors.

\subsection{Light-curve modeling and energy budget}

\begin{figure*}[t]
\centering
\includegraphics[width=0.49\textwidth]{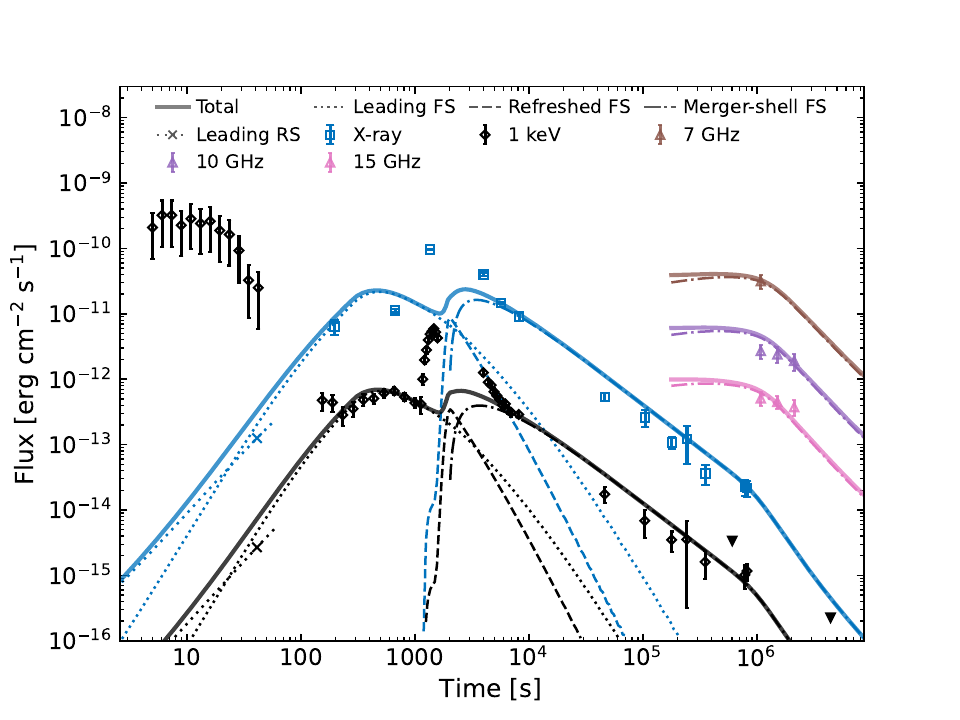}
\hfill
\includegraphics[width=0.49\textwidth]{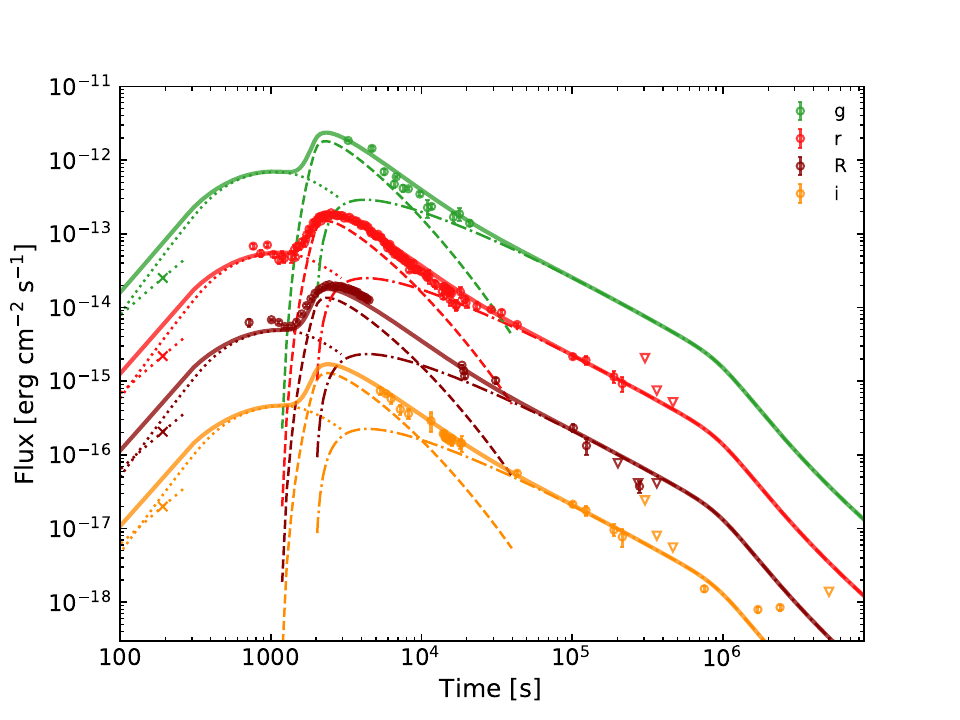}
\caption{
Multiwavelength observations of EP250302a compared with
the fitted light curves of our refreshed-shock model.
\textit{Left panel:}
X-ray and radio observations and the fitted light curves.
The early $1$-keV data (black) trace the prompt emission
with a duration of $\sim42$ s, followed by an early
afterglow bump peaking at $\sim600$ s.
A narrow X-ray flare begins near $1.1$ ks and peaks near
$1.5$ ks, followed by a declining afterglow observed
after a gap in the observations.
The $0.5$--$10$ keV data (blue) are fewer in number than
the $1$-keV data, while their temporal evolution is
very similar.
The radio observations at $7$ GHz (light brown),
$10$ GHz (light purple), and $15$ GHz (light pink)
cover a short time interval.
\textit{Right panel:}
Optical observations and model light curves in the
$g$ (green), $r$ (red), $R$ (dark red), and $i$ (orange)
bands.
The optical rebrightening begins near $1.3$ ks and
peaks near $2.5$ ks, with a broader profile that is
clearly different from that of the narrow X-ray flare.
For clarity, the $1$-keV light curve is multiplied by
$10^{-1}$, and the $7$, $10$, and $15$ GHz light curves
by $10^{7}$, $10^{6}$, and $10^{5}$, respectively.
The $g$, $r$, $R$, and $i$ light curves are multiplied
by $1$, $10^{-1}$, $10^{-2}$, and $10^{-3}$, respectively.
The broadband X-ray flux ($0.5$--$10$ keV) is unscaled.
The downward triangles denote upper limits.
All fluxes are expressed as $\nu F_\nu$, except for
the $0.5$--$10$ keV X-ray measurements and model curves,
which represent band-integrated energy fluxes.
All data are taken from \citet{Fu2026EP250302a}
and \citet{OConnor2026EP250302a}.
In both panels, the model light curves are drawn
in the same colors as the corresponding data.
The total flux is shown by the solid lines.
The dotted lines with and without cross markers
represent the flux contributions from the leading
reverse shock (RS) and forward shock (FS), respectively.
The refreshed forward shock is represented by the
dashed lines, while the associated reverse-shock
contribution is included in the total flux but is
not plotted separately.
After the refreshed forward shock enters the unshocked
CBM or vanishes within the shocked leading shell,
the merged-shell forward shock (dash-dotted lines)
gradually dominates the modeled afterglow flux.
Note that the prompt emission and the narrow X-ray
flare are excluded from the fit, and the late-time
supernova contribution at $t\gtrsim10^{6}$ s is not
included in the model.
}
\label{fig:lc}
\end{figure*}

Figure~\ref{fig:lc} shows the multiwavelength observations
of EP250302a together with the light curves calculated
from our model using the posterior median parameters
in Table~\ref{tab:parameters}.
In the left panel, we show the X-ray observations in
the $0.5$--$10$ keV band (blue) and at $1$ keV (black),
covering the prompt emission ($\sim0$--$42$ s),
the early afterglow bump (peaking at
$\sim600$ s), the X-ray flare (peaking at $\sim1.5$ ks),
and the long-lasting decline at $t\gtrsim10^{4}$ s.
The $7$, $10$, and $15$ GHz radio data are plotted
in light brown, purple, and pink, respectively.
In the right panel, the $g$ (green), $r$ (red),
$R$ (dark red), and $i$ (orange) light curves show
a broader rebrightening profile that peaks later than
the narrow X-ray flare, suggesting different physical
origins for the optical rebrightening and the X-ray flare.
Besides, the late-time optical excess
($t\gtrsim10^{6}$ s) in the $i$ band may be attributed
to supernova emission \citep{OConnor2026EP250302a}.
Upper limits are indicated by downward-pointing triangles.
All model light curves are plotted in the same colors
as the corresponding multiwavelength data.
The total flux is represented by solid lines, while
the contributions from the leading forward shock (FS)
and reverse shock (RS) are represented by dotted lines
without and with cross markers, respectively.
The refreshed forward shock is shown by dashed lines,
while the associated reverse-shock contribution is
included in the total flux but is not plotted separately.
The dash-dotted lines show the contribution from the
merged-shell forward shock after the refreshed forward
shock either enters the unshocked CBM or vanishes
within the shocked leading shell.

In Figure~\ref{fig:lc}, we find that the early $1$-keV bump
can be explained by the forward shock driven by the
prompt shell, consistent with the analysis of
\citet{Fu2026EP250302a}.
When the late shell associated with the X-ray flare
catches up with the external shock driven by the prompt
shell, the slow-cooling electrons previously accelerated
by the leading forward shock are transferred into the
downstream region of the refreshed forward shock and
gain additional energy through adiabatic compression\footnote{
According to Equation~\ref{eq:mapping}, these electrons
gain additional energy through adiabatic compression
at the refreshed forward shock, with their Lorentz
factors increasing by a factor of approximately
$C_{\rm RH}^{1/3}$ in the relativistic-electron limit.
Even for a mildly relativistic refreshed forward shock,
with a relative Lorentz factor between the downstream
and upstream fluids of $\Gamma_{21}\sim1$, the compression
ratio would be $C_{\rm RH}\simeq4$ if we adopted the
approximation $C_{\rm RH}\simeq4\Gamma_{21}$.
In this situation, the energies of the transferred
electrons increase by a factor of $\simeq1.59$,
corresponding to a fractional energy gain of
$\simeq59\%$.
}.
Besides, the pre-existing magnetic field in the downstream
region of the leading forward shock is also amplified
by compression, with its strength increasing by a factor
of $\sim3.3$ for $C_{\rm RH}\simeq4$, according to
Equation~\ref{eq:field}.
Both factors contribute to the optical rebrightening, with the total optical flux at the rebrightening peak reaching $\sim5-6$ times that of the leading forward shock at the same time.
At later times, the merged-shell forward shock propagating into the unshocked CBM dominates the multi-wavelength afterglow emission.

\begin{figure*}[t]
\centering
\includegraphics[width=\textwidth]{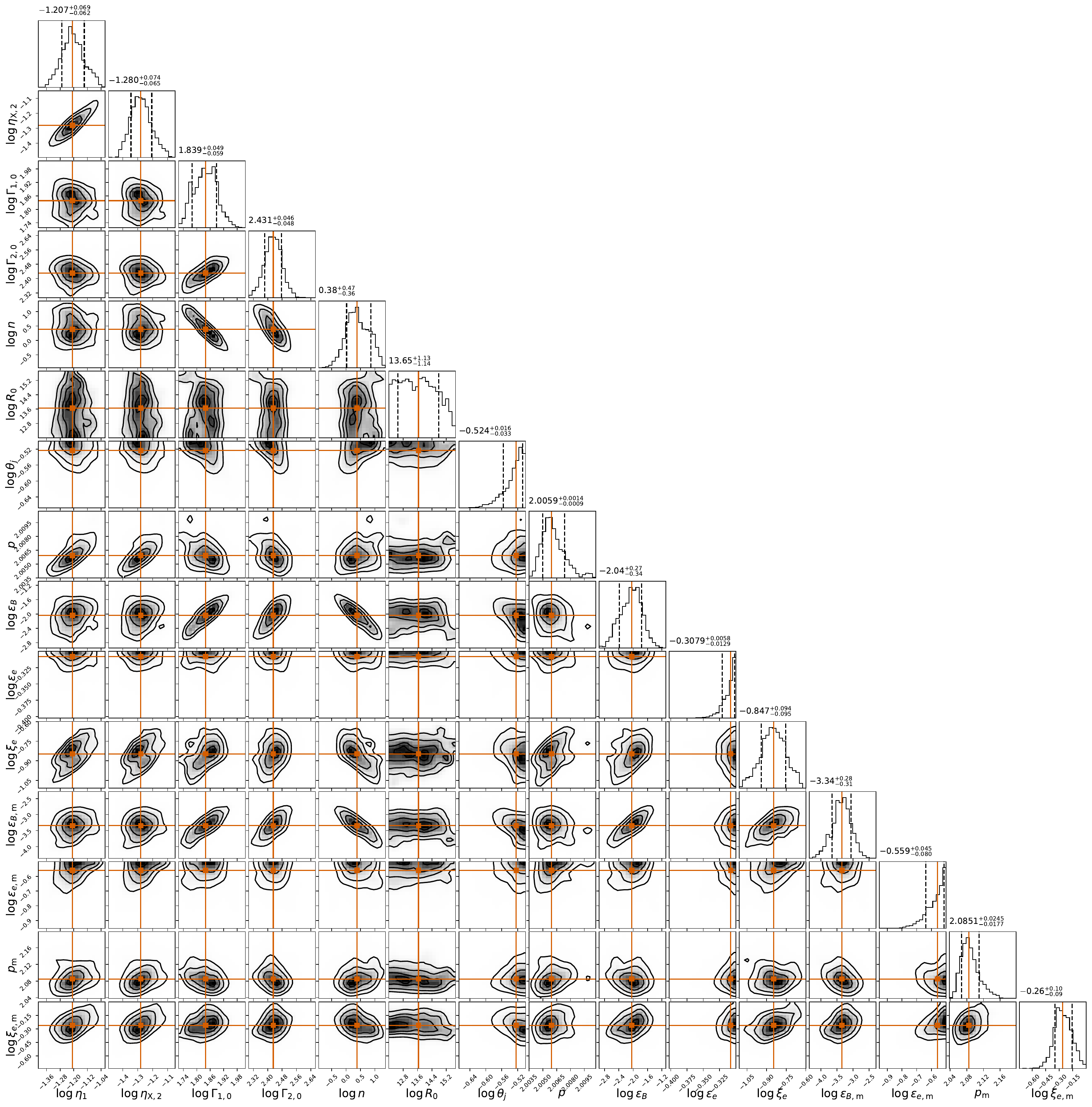}
\caption{
Marginalized one- and two-dimensional posterior distributions
of the model parameters from MCMC sampling.
The vertical dashed lines in the diagonal panels mark the
16th, 50th, and 84th percentiles.
The values above these panels give the medians and the
corresponding central 68\% credible intervals.
Orange lines indicate the median parameter values.
All logarithms are base 10.
}
\label{fig:posterior}
\end{figure*}

The model light curves are calculated using the posterior median parameters from our MCMC analysis.
Table~\ref{tab:parameters} summarizes the posterior medians and central $68\%$ credible intervals of the model parameters, while Figure~\ref{fig:posterior} presents the marginalized posterior distributions and illustrates the parameter degeneracies.
The MCMC results allow us to examine the energy budget underlying the optical rebrightening.
In previous work, \citet{Fu2026EP250302a} did not treat the radiative efficiencies as free parameters.
They fixed the isotropic-equivalent kinetic energy of the prompt shell at $2\times10^{52}$ erg (corresponding to a radiative efficiency of $\sim9\%$) and assumed that the late shell associated with the X-ray flare carried five times this kinetic energy.
These assumptions imply a very low X-ray radiative efficiency of approximately $0.57\%$ for the late-time X-ray flare.
Our MCMC results indicate comparable radiative efficiencies of $\eta_1\simeq6.2\%$ and $\eta_{{\rm X},2}\simeq5.3\%$ for the prompt emission and the X-ray flare, respectively, with overlapping central $68\%$ credible intervals.
Using $E_{\rm k,iso}=E_{\rm rad,iso}(1-\eta)/\eta$ with the adopted isotropic-equivalent radiated energies of $2\times10^{51}$ and $5.7\times10^{50}$ erg for the prompt emission and the X-ray flare, respectively, we obtain $\Ek{1}\simeq3.02\times10^{52}$ erg and $\Ek{2}\simeq1.03\times10^{52}$ erg at the posterior median parameters.
The corresponding kinetic-energy ratio is $\Ek{2}/\Ek{1}\simeq0.34$, so the late shell carries approximately one-third of the kinetic energy of the prompt shell, compared with the factor of five adopted by \citet{Fu2026EP250302a}.
This suggests that, under the adopted radiated-energy estimates, a substantial decrease in radiative efficiency from the prompt episode to the late X-ray flare is not required.

\begin{table}[t]
\centering
\caption{Parameter estimates from the MCMC analysis.
\label{tab:parameters}}
\small
\begin{tabular*}{\columnwidth}{@{\extracolsep{\fill}}lc@{}}
\hline\hline
Parameter & Posterior median estimate\\
\hline
$\eta_1$
  & $0.0620^{+0.0107}_{-0.0083}$\\
$\eta_{{\rm X},2}$
  & $0.0525^{+0.0097}_{-0.0073}$\\
$n\ ({\rm cm}^{-3})$
  & $2.41^{+4.79}_{-1.37}$\\
$\Gamma_{1,0}$
  & $69.0^{+8.2}_{-8.8}$\\
$\Gamma_{2,0}$
  & $269.7^{+30.3}_{-28.2}$\\
$\theta_j\ ({\rm rad})$
  & $0.300^{+0.011}_{-0.022}$\\
$R_0\ ({\rm cm})$
  & $(4.48^{+56.56}_{-4.16})\times10^{13}$\\
$p$
  & $2.0059^{+0.0014}_{-0.0009}$\\
$\epsilon_{\rm e}$
  & $0.4922^{+0.0067}_{-0.0144}$\\
$\epsilon_B$
  & $(9.17^{+7.98}_{-5.02})\times10^{-3}$\\
$\xi_{\rm e}$
  & $0.142^{+0.034}_{-0.028}$\\
$p_{\rm m}$
  & $2.085^{+0.025}_{-0.018}$\\
$\epsilon_{\rm e,m}$
  & $0.276^{+0.030}_{-0.046}$\\
$\epsilon_{B,\rm m}$
  & $(4.53^{+4.10}_{-2.29})\times10^{-4}$\\
$\xi_{\rm e,m}$
  & $0.55^{+0.15}_{-0.10}$\\
\hline
\end{tabular*}
\par\smallskip
\begin{minipage}{\columnwidth}
\small\textsc{Note---} Values are posterior medians, with lower and upper uncertainties
defined by the differences between the median and the 16th and 84th percentiles of the marginalized posterior distributions, respectively.
All parameters are reported in linear units.
The microphysical parameters without the subscript ``m'' describe the leading forward shock and are also assigned to the trailing reverse shock; ``m'' denotes the merged-shell forward shock propagating into the unshocked CBM.
\end{minipage}
\end{table}

\section{Discussion and Conclusions}\label{sec:discussion}

We develop a refreshed-shock model that follows the cooling history,
transfer, and compression-induced energization of previously
shock-accelerated electrons, together with the compression of the
pre-existing magnetic field (Section~\ref{sec:model}).
Applied to EP250302a, the model explains the optical rebrightening
in a scenario where the prompt shell, responsible for the initial
$\sim42$~s of prompt emission, drives a forward shock that sweeps up
the circumburst medium and accelerates electrons to ultrarelativistic
energies.
A fraction of the shock-dissipated energy is then stored in the
slow-cooling electrons and the magnetic field.
When the late shell associated with the X-ray flare peaking at
$\sim1.5$~ks catches up with the leading blast wave, the collision
produces a refreshed shock whose forward shock transfers these
upstream electrons and the pre-existing magnetic field into its
downstream region.
The transferred electrons gain energy through adiabatic compression
and radiate in the compressed magnetic field, giving rise to the
enhanced synchrotron emission observed as the optical rebrightening
of EP250302a (Figure~\ref{fig:lc}).

During this transfer, the slow-cooling electrons retain much of the
energy deposited by the earlier shock, while adiabatic compression
approximately preserves the local power-law slope of their
distribution.
The optical spectral index during the rebrightening therefore remains
similar to its pre-rebrightening value, provided the optical bands
stay within the same power-law synchrotron segment (e.g.,
\citealp{1998ApJ...497L..17S}); the optical light curves should
consequently evolve approximately achromatically.
The multiband optical evolution of EP250302a is consistent with this
expectation \citep{Fu2026EP250302a}.
Combining the posterior median radiative efficiencies of the prompt
emission and the late X-ray flare with the adopted radiated energies
(Table~\ref{tab:parameters} and Figure~\ref{fig:posterior}) yields a
late-to-prompt isotropic-equivalent kinetic-energy ratio of
approximately $0.34$.

Previous refreshed-shock studies have invoked late ejecta carrying
substantially more kinetic energy than the initial ejecta to explain
rebrightenings or plateaus in GRB and EP afterglows
\citep{Laskar2018GRB140304A,Lamb2019GRB160821B,Pieterse2026GRB210704A,Fu2026EP250302a,AnguloValdez2026GRB250221A}.
When the emission of transferred electrons in the compressed
pre-existing magnetic field is neglected, the kinetic-energy
injection required to reproduce the rebrightening is overestimated;
if the associated X-ray flare radiates only a small fraction of this
kinetic energy, the inferred flare efficiency becomes low.
Jet-propagation simulations, however, indicate that reduced mixing
can lower the baryon entrainment of later outflows
\citep{Gottlieb2021Structure,Gottlieb2025}, and a photospheric flare
with lower baryon loading should radiate more efficiently
\citep{Gottlieb2019Photosphere}.
Our EP250302a model yields prompt and late-flare radiative
efficiencies of $\sim6.2\%$ and $\sim5.3\%$, respectively, with
overlapping central $68\%$ credible intervals.
On the one hand, the optical rebrightening therefore does not require
a substantial drop in radiative efficiency between the two episodes,
alleviating the tension with an extremely inefficient late flare.
On the other hand, these comparable efficiencies inform the
interpretation of the central engine: they are consistent with
similar radiative conditions in the two episodes, although they do
not uniquely determine the accretion history or emission mechanism,
which may involve accretion-state transitions or fallback accretion
as proposed for other GRBs \citep{Sun2024GRB240529A}.

Our model does not include additional nonthermal acceleration of the
hot upstream electrons, since such acceleration may be suppressed in
sufficiently magnetized perpendicular shocks (e.g.,
\citealp{2018MNRAS.477.5238P}); the transferred slow-cooling
electrons nevertheless provide sufficient flux to explain the
rebrightening.
By contrast, some studies invoke an explicit re-acceleration
scenario, in which a newly formed forward shock reheats and
re-accelerates electrons previously swept up by the leading shock
\citep{Akl2026}.
Our calculations further assume that the two shells share the same
opening angle; unequal opening angles would produce an angularly
structured external shock with angular variations in energy per unit
solid angle and bulk Lorentz factor, as proposed for several EP and
GRB afterglows (e.g., GRB~060729, \citealp{Geng2025GRB060729};
EP251222b/GRB~251222A, \citealp{2026arXiv261021583S}).

In summary, we identify previously shocked electrons as an important
energy reservoir in refreshed shocks: energized by adiabatic
compression and radiating in the compressed pre-existing magnetic
field, the transferred slow-cooling electrons explain the optical
rebrightening of EP250302a without requiring a kinetically dominant
late shell or an implausibly low flare efficiency.
A larger and more diverse EP sample will allow this picture to be
tested across a broader range of rebrightening transients, in
particular by searching for direct evidence of nonthermal
re-acceleration as refreshed shocks propagate into hot, magnetized
material.
More precise measurements of the baryon loading of the ejecta
driving late X-ray flares, combined with models of accretion, jet
launching, and propagation, would help distinguish fallback accretion
from other central-engine scenarios and pin down the mass of the
fallback material.

\begin{acknowledgments}
This work is supported by the special funding for Guangxi Bagui Youth Scholars (D.-B. L.), the National Natural Science Foundation of China (grant Nos.~112494575 and 2273005), the special funding for Guangxi Bagui Scholars Programme (X.-G. W.), and the Guangxi Talent Program (“Highland of Innovation Talents”).
\end{acknowledgments}
\bibliographystyle{aasjournalv7}
\bibliography{references}
\end{document}